\documentclass[aps,pra,twocolumn,superscriptaddress,longbibliography,floatfix]{revtex4-2}
\usepackage[utf8]{inputenc}
\usepackage[T1]{fontenc}
\usepackage{amsmath,amssymb,amsthm,bm,dcolumn,graphicx}
\newcolumntype{d}[1]{D{.}{.}{#1}}
\usepackage[colorlinks=true,allcolors=blue]{hyperref}

\newtheorem{theorem}{Theorem}
\newtheorem{proposition}{Proposition}
\newtheorem{corollary}{Corollary}
\DeclareMathOperator{\Tr}{Tr}
\DeclareMathOperator{\Imm}{Im}
\DeclareMathOperator{\Ree}{Re}
\newcommand{\ep}{e_{\mathrm p}}
\newcommand{\id}{\openone}
\newcommand{\SU}{\mathrm{SU}}
\newcommand{\SO}{\mathrm{SO}}
\newcommand{\Sp}{\mathrm{Sp}}
\newcommand{\Or}{\mathrm{O}}
\newcommand{\ii}{\mathrm i}
\newcommand{\dd}{\mathrm d}
\newcommand{\sixj}[6]{\begin{Bmatrix}#1&#2&#3\\#4&#5&#6\end{Bmatrix}}

\begin{document}

\title{Entangling power of Lie-group-symmetric Yang-Baxter gates}

\author{Durgun Duran}
\email{durgun.duran@bozok.edu.tr}
\homepage{https://orcid.org/0000-0002-9458-3715}
\affiliation{Department of Physics, Faculty of Science and Arts, Yozgat Bozok University, 66200 Yozgat, T\"urkiye}

\date{\today}

\begin{abstract}
Unitary solutions of the Yang-Baxter equation that commute with a Lie group $G$ are two-qudit gates, and most studies of them ask whether they entangle. We ask how much they entangle. For any unitary that commutes with
$\pi(g)\otimes\pi(g)$ on two $d$-dimensional systems, we prove that the entangling power, normalized by the universal upper bound $(d-1)/(d+1)$, obeys $r\le 1-n/[2(d^2-1)]$, where $n$ is the number of linearly independent
traceless symmetry generators in the representation. The bound is attained by $\SU(N)$ in the fundamental representation, where it equals $1/2$ for every $N$. We then evaluate $r$ for the rational $R$ matrices of the
classical groups. For the spin-$s$ representation of $\SU(2)$ at a fixed spectral parameter $u$, we prove that $r$ tends to a limit as $s\to\infty$, and we give this limit in closed form; it approaches $1$ as $u$ grows.
When the ratio $u/d$ is held fixed, a semiclassical analysis predicts that $(1-r)d^2$ grows as $\ln d$, with a coefficient that agrees with exact sums up to $d=1281$. If $u$ is instead optimized for each $d$, the same argument
gives the slower growth $(1-r)d^2\simeq(\tfrac32\ln d)^{2/3}$, whereas the bound alone would allow this quantity to stay constant. For the vector representations of $\Or(N)$ and $\Sp(N)$, every symmetric gate satisfies
$r=\tfrac12\sin^2 2\alpha+O(1/N^2)$, so that the value $1/2$ found for $\SU(N)$ returns at large $N$. For $\Or(4)$, we further prove the exact maximum $r=29/40$ and characterize all symmetric gates that attain it.
\end{abstract}

\maketitle

\section{Introduction}

The Yang-Baxter equation (YBE) first appeared in the solution of a one-dimensional many-body problem~\cite{Yang1967} and of the eight-vertex model~\cite{Baxter1972}, and its solutions, the $R$ matrices, are now classified to
a large extent through Lie algebras and quantum groups~\cite{Jimbo1989,Isaev2025}. When an $R$ matrix is unitary, it is also a quantum gate acting on two $d$-level systems. Kauffman and Lomonaco~\cite{KauffmanLomonaco2004}
showed that such gates, taken together with single-qubit gates, are universal whenever they entangle, and Dye~\cite{Dye2003} listed the unitary solutions of the constant equation for qubits. Later work has linked the entangling
property to knot invariants~\cite{Alagic2016}, constructed families in every dimension~\cite{Chen2009,Pourkia2025,Chouraqui2024}, and described the geometry of two-qubit Yang-Baxter gates (YBGs)~\cite{Zhang2024}. The coherence,
correlations and metrological use of two-qubit systems generated by Yang-Baxter matrices have been examined as well~\cite{Duran2020a,Duran2020b,Duran2020c,Duran2021,Duran2022,Turkmen2025,Duran2025}.

Much of this literature is concerned with whether a gate entangles, whereas the question of how much it entangles has been treated mainly for qubits. A natural measure is the entangling power of Zanardi, Zalka, and Faoro
~\cite{Zanardi2000,Zanardi2001}, which is the average entanglement that the gate creates from random product states. Padmanabhan, Sugino, and Trancanelli~\cite{Padmanabhan2021} computed it for two-qubit braiding gates,
and Low and Goswami~\cite{LowGoswami2026} did so for the two-magnon scattering matrix of the spin-$1/2$ Heisenberg chain, where they name higher-rank models with $d\ge3$ as a direction for future work. A related quantity,
the operator entanglement generated by circuits of constant YBGs, was bounded by Pozsgay~\cite{Pozsgay2026}.

Independently of integrability, the entangling power of symmetric unitaries has been studied in scattering theory because a rotationally invariant $S$ matrix is a gate on the spins of the outgoing particles. The entangling
power is known for spin 1~\cite{Kirchner2024}, for every spin in terms of $6j$ symbols~\cite{Beane2026}, and for the fundamental representation of $\SU(N)$~\cite{LowMcGinnis2026,Jonnadula2020}; other $\SU(N)$ channels are
considered in Ref.~\cite{Lyu2026}. A symmetric gate cannot reach the largest entangling power. This was proved for $\SU(2)$ by Li \emph{et al.}~\cite{Li2017} in the form that no $\SU(2)$-invariant perfect tensor with four
legs exists, although random invariant tensors come close to being perfect when the spin is large~\cite{Li2018}. For continuous symmetries in general, the same conclusion follows from the absence of covariant codes that
correct erasures~\cite{EastinKnill2009,Hayden2021} and from results on invariant states~\cite{Bernards2024,Otto2026}. What these works leave open is an explicit bound that shows how the gap depends on the group, and the
position of integrable gates with respect to that bound.

This paper addresses both points. In Sec.~\ref{sec:setup} we fix the notation and recall the known formula for symmetric gates. Section~\ref{sec:bound} contains the first result, a bound valid for every compact Lie group
(Theorem~\ref{th:bound}). Section~\ref{sec:spin} treats the rational spin-$s$ $R$ matrix: we prove the existence and the closed form of its large-spin limit at fixed spectral parameter (Theorem~\ref{th:limit}), and we then
study the regime in which the spectral parameter grows with the dimension, where the optimum lies. The vector representations of the orthogonal and symplectic groups are the subject of Sec.~\ref{sec:vector} (Theorem~\ref{th:vector}).
We discuss the results in Sec.~\ref{sec:discussion}, and the longer proofs are collected in the Appendixes. To our knowledge, Theorems~\ref{th:bound}--\ref{th:vector} have not been reported before.

\section{Symmetric gates and their entangling power}\label{sec:setup}

\subsection{Entangling power}

Let $V=\mathbb C^d$ and let $U$ be a unitary on $V\otimes V$. We write $S$ for the swap operator. The entangling power $\ep(U)$ is the mean linear entropy, $1-\Tr\rho_A^2$, of the state $U|\psi\rangle|\phi\rangle$
when $|\psi\rangle$ and $|\phi\rangle$ are drawn independently from the Haar measure. It can be expressed through the operator entanglement~\cite{Zanardi2001}
\begin{equation}
E(U)=1-\sum_i\lambda_i^2,\qquad U=d\sum_i\sqrt{\lambda_i}\,A_i\otimes B_i,
\end{equation}
where $\{A_i\}$ and $\{B_i\}$ are orthonormal with respect to the Hilbert-Schmidt product and $\sum_i\lambda_i=1$. The relation reads~\cite{Zanardi2001}
\begin{equation}
\ep(U)=\Big(\frac{d}{d+1}\Big)^2\big[E(U)+E(US)-E(S)\big],
\label{eq:ep}
\end{equation}
with $E(S)=1-1/d^2$. Since $E\le 1-1/d^2$, the entangling power is at most $(d-1)/(d+1)$, and we use the normalized quantity
\begin{equation}
r(U)=\frac{d+1}{d-1}\,\ep(U)=1-\frac{\delta+\delta_S}{1-1/d^2},
\label{eq:r}
\end{equation}
where
\begin{equation}
\delta=1-\frac{1}{d^2}-E(U),\qquad \delta_S=1-\frac{1}{d^2}-E(US)
\label{eq:delta}
\end{equation}
are non-negative. Hence $r=1$ holds only when both $U$ and $US$ have a flat operator-Schmidt spectrum. Gates of this kind are called 2-unitary and correspond to four-leg perfect tensors.

The normalization refers to the universal upper bound $(d-1)/(d+1)$. For two qubits this bound cannot be reached: the maximum entangling power is $2/9$~\cite{Zanardi2000}, which corresponds to $r=2/3$.

\subsection{Symmetric gates}

Let $G$ be a compact connected Lie group and $\pi$ a unitary representation of $G$ on $V$. We call $U$ symmetric if
\begin{equation}
[U,\pi(g)\otimes\pi(g)]=0\qquad\text{for all } g\in G.
\label{eq:sym}
\end{equation}
If $V\otimes V=\bigoplus_J V_J$ contains no irreducible component twice, Schur's lemma gives
\begin{equation}
U=\sum_J\rho_J P_J,\qquad |\rho_J|=1,
\end{equation}
where $P_J$ is the projector onto $V_J$. The symmetry also fixes the operator-Schmidt decomposition. The reshuffled matrix of $U$ commutes with the action of $G$ on $V\otimes V^*=\bigoplus_k W_k$, so that it is
a constant $c_k$ on each $W_k$, provided that the $W_k$ are inequivalent. Consequently, the Schmidt probabilities are $p_k=|c_k|^2/d^2$, each repeated $D_k=\dim W_k$ times, and we arrive at the following statement.

\begin{proposition}\label{pr:formula}
For a symmetric gate with multiplicity-free $V\otimes V$ and $V\otimes V^*$,
\begin{equation}
E(U)=1-\sum_kD_k\,p_k^2,\qquad \sum_kD_k\,p_k=1,
\label{eq:Ek}
\end{equation}
and the $c_k$ are linear functions of the eigenphases, $c_k=\sum_JM_{kJ}\rho_J$, where $M$ is the crossing matrix of the representation.
\end{proposition}

The proposition is not new. For $\SU(2)$ with spin $s$, where $D_k=2k+1$ and
\begin{equation}
M_{kJ}=(-1)^{2s+J+k}(2J+1)\sixj ssJssk,
\label{eq:6j}
\end{equation}
it was derived by Beane and Farrell~\cite{Beane2026}, and the argument for a general group is the same. The product $US$ is handled in the same way, since $S$ equals $+1$ or $-1$ on each $V_J$; for spin $s$ it replaces
$\rho_J$ by $(-1)^{2s+J}\rho_J$. We denote the corresponding probabilities by $q_k$.

If $V$ is irreducible, a symmetric gate that maps every product state to a product state must be a phase times $\id$ or $S$, because Schur's lemma forces each local factor to be a scalar. According to the theorem of
Brylinski and Brylinski~\cite{Brylinski2002}, every other symmetric gate is universal when it is combined with all single-qudit gates. In particular, the rational $R$ matrices considered below are universal in this sense
for $0<|u|<\infty$, and the remaining question is quantitative.

\subsection{Fundamental representation of \texorpdfstring{$\SU(N)$}{SU(N)}}

The simplest example is $V=\mathbb C^N$ with $G=\SU(N)$, for which $V\otimes V$ consists of the symmetric and the antisymmetric subspace. Up to a phase, a symmetric gate is a fractional power of the swap,
\begin{equation}
U=\cos\alpha\,\id+\ii\sin\alpha\,S.
\label{eq:frac}
\end{equation}
Its probabilities are $\cos^2\alpha+N^{-2}\sin^2\alpha$, which occurs once, and $N^{-2}\sin^2\alpha$, which occurs $N^2-1$ times. The probabilities of $US$ follow after the exchange of $\cos\alpha$ and $\sin\alpha$.
Equation~\eqref{eq:r} then becomes
\begin{equation}
r=\frac{1}{2}\sin^2 2\alpha\le\frac{1}{2}.
\label{eq:SUN}
\end{equation}
This result was obtained by Jonnadula \emph{et al.}~\cite{Jonnadula2020} and written in $\SU(N)$ language by Low and McGinnis~\cite{LowMcGinnis2026}. The largest value, reached by the square root of the swap, does
not depend on $N$. We show next that it is a special case of a general bound.

\section{Bound for a general symmetry group}\label{sec:bound}

\begin{theorem}\label{th:bound}
Let $\pi$ be a $d$-dimensional unitary representation of a compact connected Lie group, and let $n$ be the dimension of the space spanned by the traceless parts of its generators. Every unitary $U$ that satisfies 
Eq.~\eqref{eq:sym} obeys
\begin{equation}
r(U)\le 1-\frac{n}{2(d^2-1)} .
\label{eq:bound}
\end{equation}
\end{theorem}

\begin{proof}
For $n=0$, the statement follows directly from Eq.~\eqref{eq:r}. We therefore assume $n>0$. Choose Hermitian traceless operators $H_1,\dots,H_n$ that span the space in question and satisfy $\Tr(H_aH_b)=\delta_{ab}$. 
Since a multiple of the identity commutes with everything, $U$ commutes with $H_a\otimes\id+\id\otimes H_a$. Define the overlaps
\begin{align}
m_a&=\frac{1}{d}\Tr\big[U(H_a\otimes\id)U^\dagger(H_a\otimes\id)\big],\\
m_a'&=\frac{1}{d}\Tr\big[U(H_a\otimes\id)U^\dagger(\id\otimes H_a)\big].
\end{align}
The conservation law implies that
\begin{equation}
m_a+m_a'=\frac{1}{d}\Tr\big[(H_a\otimes\id)(H_a\otimes\id+\id\otimes H_a)\big]=1.
\label{eq:conserve}
\end{equation}
Now consider the Choi state of $U$ and let $\sigma$ be its reduced state on the first input and the first output. Its purity is $\Tr\sigma^2=1-E(U)$, and $m_a=d\,\Tr[\sigma\,(H_a^{T}\otimes H_a)]$. Because $H_a$ is traceless,
only the difference $\Delta=\sigma-\id/d^2$ contributes, and $\Tr\Delta^2=\delta$. The operators $H_a^T\otimes H_a$ are orthonormal, so that their sum has Hilbert-Schmidt norm $\sqrt n$. The Cauchy-Schwarz inequality therefore
yields $\sum_am_a\le d\sqrt{n\delta}$. The same argument applied to the first input and the second output, whose reduced state has purity $1-E(US)$, gives $\sum_am_a'\le d\sqrt{n\delta_S}$. Summing Eq.~\eqref{eq:conserve} 
over $a$, we find
\begin{equation}
n\le d\sqrt n\,\big(\sqrt{\delta}+\sqrt{\delta_S}\big)\le d\sqrt{2n(\delta+\delta_S)},
\end{equation}
which means that $\delta+\delta_S\ge n/(2d^2)$. Inserting this in Eq.~\eqref{eq:r} completes the proof.
\end{proof}

\begin{corollary}\label{co:equality}
Let $\sigma$ and $\sigma'$ be the reduced Choi states of $U$ on the first input and, respectively, the first and the second output. Equality holds in Eq.~\eqref{eq:bound} if and only if
\begin{equation}
\sigma=\sigma'=\frac{\id}{d^2}+\frac{1}{2d}\sum_{a=1}^{n}H_a^T\otimes H_a.
\label{eq:equality}
\end{equation}
In that case $\delta=\delta_S=n/(4d^2)$ and $m_a=m_a'=1/2$ for every $a$.
\end{corollary}

\begin{proof}
Let $X=\sum_aH_a^T\otimes H_a$, for which $\Tr X^2=n$. Equality requires that both Cauchy-Schwarz inequalities be saturated, so that $\sigma-\id/d^2=\lambda X$ and $\sigma'-\id/d^2=\lambda'X$ with 
$\lambda,\lambda'\ge0$, and that $\delta=\delta_S$, i.e., $\lambda=\lambda'$. As $m_a=d\lambda$ and $m_a'=d\lambda'$, Eq.~\eqref{eq:conserve} fixes $\lambda=1/(2d)$. Conversely, Eq.~\eqref{eq:equality} 
gives $\delta+\delta_S=n/(2d^2)$, which is equality in Eq.~\eqref{eq:bound}.
\end{proof}

At the bound, the correlation of each conserved charge with the input is thus shared equally between the two outputs. Since $\sigma$ is a state, the right-hand side of Eq.~\eqref{eq:equality} must also be 
positive semidefinite. This condition is necessary but does not guarantee that a suitable $U$ exists. For spin $s$ it fails when $s>2$, as shown in Appendix~\ref{app:positive}.

If $G$ is simple and $\pi$ is not trivial, then $n=\dim G$. Irreducibility is not required, nor is the absence of multiplicities, and a single conserved additive charge that is not proportional to the identity 
already gives a bound with $n=1$. For the fundamental representation of $\SU(N)$ we have $n=N^2-1=d^2-1$, so that Eq.~\eqref{eq:bound} reads $r\le1/2$, which Eq.~\eqref{eq:SUN} saturates. For spin $s$ the bound 
is $r\le1-3/[2(d^2-1)]$ with $d=2s+1$.

The proof has a simple physical content. The charge $H_a$ that enters through the first system must leave through one of the two outputs, and it leaves a correlation between the input and that output. A gate 
with $r=1$ admits no such correlation. The more independent charges there are, the larger the unavoidable correlation is, and this explains the factor $n$.

We now compare Eq.~\eqref{eq:bound} with what follows from the theory of covariant codes~\cite{Faist2020,Zhou2021,LiuZhou2023,Kubica2021,Yang2022,Kong2022}. A symmetric gate defines a covariant code that 
encodes $V$ into $V\otimes V\otimes V^*$, for which bounds on the erasure error are available. In Appendix~\ref{app:codes} we translate the charge-leakage argument of Faist \emph{et al.}~\cite{Faist2020} 
into the present language and obtain
\begin{equation}
r\le1-\frac{2/15}{d^2-1}
\label{eq:codebound}
\end{equation}
for irreducible $\pi$. The two bounds have the same dependence on $d$ at fixed $n$, but Eq.~\eqref{eq:bound} is stronger by the factor $15n/4$. In addition, only Eq.~\eqref{eq:bound} grows with the dimension 
of the group and is attained.

For $\SU(2)$ the bound can be sharpened slightly. Equality in Theorem~\ref{th:bound} would require probabilities $p_k$ that decrease linearly with $k(k+1)$ and that become negative at $k=2s$ if $s>2$. 
Imposing $p_k\ge0$ leads to a convex problem that is solved in Appendix~\ref{app:positive}. The resulting limit agrees with Theorem~\ref{th:bound} for $s\le2$, whereas for large spin it becomes
\begin{equation}
\liminf_{d\to\infty}\,(1-r)\,d^2\ge\frac{14}{9}
\label{eq:149}
\end{equation}
instead of $3/2$.

\section{Spin-\texorpdfstring{$s$}{s} representations of \texorpdfstring{$\SU(2)$}{SU(2)}}\label{sec:spin}

\subsection{The \texorpdfstring{$R$}{R} matrix}

We write the YBE in its braid form,
\begin{equation}
R_{12}(u)R_{23}(u+v)R_{12}(v)=R_{23}(v)R_{12}(u+v)R_{23}(u).
\label{eq:ybe}
\end{equation}
Its rational $\SU(2)$-symmetric solution on two spins $s$ was found by Kulish, Reshetikhin, and Sklyanin~\cite{KRS1981}, who also showed that it is unique up to a common factor once the solution in the 
fundamental representation is fixed.

For a real spectral parameter $u$ the solution is unitary, with eigenphases
\begin{equation}
\rho_J(u)=\prod_{j=1}^{J}\frac{j-\ii u}{j+\ii u},\qquad J=0,1,\dots,2s.
\label{eq:rho}
\end{equation}
At $u=0$ the gate is the identity, while for $|u|\to\infty$ it tends to the swap up to a phase. Neither of these entangles, and $r(u)=r(-u)$, so that $r$ has a maximum at some finite $u^*>0$. For $s=1/2$, 
Eq.~\eqref{eq:frac} applies with $\tan\alpha=u$ (up to a sign), and hence $r=2u^2/(1+u^2)^2$.

For $s\ge1$ the YBE has further $\SU(2)$-symmetric solutions with $R(0)=\id$~\cite{Kennedy1992,Bytsko2006,Bytsko2007}: the fractional swap~\eqref{eq:frac}, the vector $R$ matrix of $\Or(d)$ for integer $s$ 
or of $\Sp(d)$ for half-integer $s$ (Sec.~\ref{sec:vector}), a solution of Temperley-Lieb type, and an exceptional one for $s=3$. For $s=1$ the $\Or(3)$ solution coincides with Eq.~\eqref{eq:rho}. Computer-based 
checks suggest that this list is complete, but no proof is known to us~\cite{Bytsko2006,Bytsko2007}. Unless stated otherwise, we refer to the family~\eqref{eq:rho}.

\subsection{Fixed spectral parameter}

\begin{figure}
\includegraphics[width=\columnwidth]{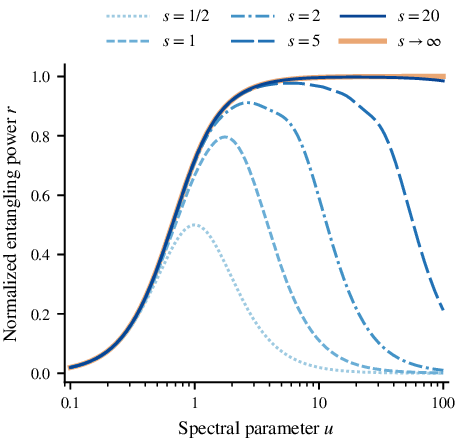}
\caption{\label{fig:spin}The spin-$s$ $R$ matrices follow a common curve until the spectral parameter becomes comparable to the dimension $d=2s+1$. Normalized entangling power $r$ of the gate with eigenphases~\eqref{eq:rho}.
The thick line is the limit of Theorem~\ref{th:limit}.}
\end{figure}

As Fig.~\ref{fig:spin} shows, the curves $r(u)$ for different spins agree with each other as long as $u$ is well below $d$. The next theorem identifies the common curve.

\begin{theorem}\label{th:limit}
For every fixed real $u\neq0$, the normalized entangling power of the spin-$s$ $R$ matrix converges as $s\to\infty$ to
\begin{equation}
r_\infty(u)=1-\sum_{k=0}^{\infty}(2k+1)w_k^2,
\label{eq:rinf}
\end{equation}
with
\begin{equation}
w_k=\frac{u^2}{(k^2+u^2)[(k+1)^2+u^2]}.
\label{eq:wk}
\end{equation}
In closed form,
\begin{equation}
r_\infty(u)=\frac{1}{2}-\frac{1+4u^3\,\Imm\psi_1(1+\ii u)}{2(1+4u^2)},
\label{eq:closed}
\end{equation}
where $\psi_1$ is the trigamma function.
\end{theorem}

The proof is given in Appendix~\ref{app:limit}. It uses the fact that the rows of the crossing matrix are discrete orthogonal polynomials in $J(J+1)$ (they belong to the Racah family~\cite{Wilson1980}), 
which tend to Legendre polynomials. The phases tend to $y^{-\ii u}$ with $y=J(J+1)/d^2$, and $w_k$ is the squared modulus of a Legendre coefficient of this function. The contribution of $US$ vanishes in 
the limit because the factor $(-1)^J$ oscillates.

The weights satisfy the sum rule $\sum_k(2k+1)w_k=1$ and decrease with $k$, and therefore $r_\infty(u)\ge1-w_0=u^2/(1+u^2)$. This has two consequences. First, $r_\infty$ approaches $1$ for large $u$,
with $r_\infty=1-1/(3u^2)+\dots$. Secondly, the maximum of $r$ over $u$ tends to $1$ as $s\to\infty$. A YBG can therefore approach the perfect-tensor value $r=1$ arbitrarily closely, although 
Theorem~\ref{th:bound} forbids it to reach this value at finite $s$. This convergence in entangling power does not imply convergence to a perfect tensor in trace norm. In fact, for every 
$\mathrm{SU}(2)$-symmetric gate on two spins $s$, the reduced Choi states of Corollary~\ref{co:equality} satisfy
\begin{equation}
\left\|\sigma-\frac{\mathbb{I}}{d^2}\right\|_1+\left\|\sigma'-\frac{\mathbb{I}}{d^2}\right\|_1\geq 1+\frac{1}{d}.
\label{eq:tracenorm}
\end{equation}
To see this, let $X=\sum_{a=1}^{3}H_a^T\otimes H_a$. Its largest and smallest eigenvalues are $3/d$ and $-3(d-1)/[d(d+1)]$, respectively, as follows from the angular momentum decomposition in Appendix~\ref{app:positive}.
Since both $\Delta=\sigma-\mathbb{I}/d^2$ and $\Delta'=\sigma'-\mathbb{I}/d^2$ are traceless, summing Eq.~\eqref{eq:conserve} over the three charges gives 
\begin{equation*}
3=d\,\mathrm{Tr}\left[(\Delta+\Delta')\left(X-\frac{3\mathbb{I}}{d(d+1)}\right)\right].
\end{equation*}
The operator in parentheses has norm $3/(d+1)$, and Eq.~\eqref{eq:tracenorm} follows from Hölder's inequality. For $d=2$, equality holds for every symmetric gate. Thus, even as $r$ approaches
unity, at least one of the two reduced Choi states remains at a finite trace distance from the maximally mixed state.

An important consequence of Eq.~\eqref{eq:tracenorm} is that asymptotically maximal entangling power does not imply asymptotic convergence to a perfect tensor in trace distance. Indeed, defining the
trace distance as $D(\rho,\omega)=\frac{1}{2}\|\rho-\omega\|_1$, we obtain
\begin{equation*}
\max\left\{
D\left(\sigma,\frac{\mathbb{I}}{d^2}\right), D\left(\sigma',\frac{\mathbb{I}}{d^2}\right)\right\}\geq \frac{d+1}{4d}.
\end{equation*}
Consequently, at least one of the two reduced Choi states remains at a trace distance of at least $1/4$ from the maximally mixed state, even in the large-spin limit. This provides a quantitative refinement, 
within the class of $\mathrm{SU}(2)$-symmetric unitary gates, of the nonexistence result for four-leg invariant perfect tensors established in Ref.~\cite{Li2017}. While the Hilbert-Schmidt deviations 
entering the entangling power can simultaneously vanish as $d\to\infty$, the corresponding trace distances cannot. The distinction arises from the dimension dependence of the relation between the two norms. 
Thus, the conservation of angular momentum imposes a persistent obstruction to perfect-tensor behavior in trace distance, even when its effect on the normalized entangling power becomes arbitrarily small.

\subsection{Spectral parameter proportional to the dimension}\label{sec:scaling}

Since the limit curve increases with $u$ whereas the curves at finite $s$ eventually fall, the best value $u^*$ must grow with $d$. Table~\ref{tab:spin} indicates that $u^*/d$ varies slowly. We therefore set 
$u=\kappa d$ with fixed $\kappa>0$ and let $d$ become large. In this regime a semiclassical picture is available. It is not a rigorous proof, but its predictions can be tested against exact sums.

At large $s$ the two spins are classical vectors $\bm S_1$ and $\bm S_2$ of length close to $d/2$ with sum $\bm J$. We put $x=J/d\in[0,1]$ and $y=x^2$. For random directions, $y$ is distributed uniformly, in 
accordance with the multiplicity $2J+1$. The gate multiplies the sector $J$ by $\rho_J$, and it therefore rotates both spins about $\bm J$ through the angle
\begin{equation}
\theta=\Big|\frac{\dd\arg\rho_J}{\dd J}\Big|=2\arctan\frac {u}{J}=2\arctan\frac{\kappa}{x}.
\end{equation}
The rank $k$ of the operator-Schmidt decomposition measures the distance between the incoming and the outgoing copy of the first spin, $k\simeq|\bm S_1'-\bm S_1|$, because the spaces $W_k$ arise from the coupling 
of the input (which transforms with $V^*$) to the output. For $US$, the vector $\bm S_1'$ is replaced by $\bm S_2'$. The component of $\bm S_1$ perpendicular to $\bm J$ has the squared length $(d^2/4)(1-y)$, and 
is opposite to that of $\bm S_2$. With $t=(k/d)^2$, elementary geometry gives
\begin{subequations}\label{eq:classical}
\begin{align}
t&=(1-y)\sin^2\frac{\theta}{2}=\frac{(1-y)\kappa^2}{y+\kappa^2},\\
t_S&=(1-y)\cos^2\frac{\theta}{2}=\frac{(1-y) y}{y+\kappa^2}.
\end{align}
\end{subequations}
The relation $t+t_S=1-y$ is the classical form of the conservation law~\eqref{eq:conserve}. Let $\varphi(t)$ and $\varphi_S(t_S)$ be the probability densities induced by the uniform distribution of $y$. 
As the $2k+1$ probabilities at rank $k$ correspond to the measure $d^2\dd t$, one expects $p_k\simeq\varphi/d^2$, so that $d^2\delta\simeq\int\varphi^2\dd t-1$.

\begin{figure*}
\includegraphics[width=0.97\textwidth]{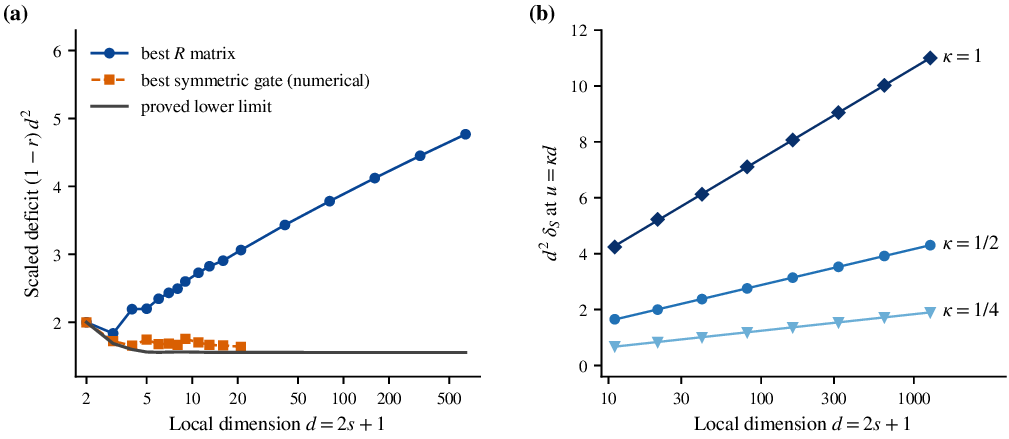}
\caption{\label{fig:cost}Measured in units of $1/d^2$, the deficit of the best $R$ matrix keeps growing slowly with $d$, asymptotically as $(\ln d)^{2/3}$ according to Eq.~\eqref{eq:opt}, whereas that of the 
best symmetric gate remains almost constant. (a) Scaled deficit $(1-r)d^2$ for the best spin-$s$ $R$ matrix, the best symmetric gate found by numerical optimization ($d\le21$), and the lower limit obtained in 
Appendix~\ref{app:positive}. (b) Growth at a fixed ratio $u/d=\kappa$, which is linear in $\ln d$: exact values of $d^2\delta_S$ (symbols) and lines with the slope predicted by Eq.~\eqref{eq:log}. The constant 
term is not predicted, and each line has been shifted to pass through the last point.}
\end{figure*}

The map $y\mapsto t$ is monotonic. Its density is smooth, and the integral yields
\begin{equation}
d^2 \delta\;\longrightarrow\;\frac{1}{3\kappa^2(1+\kappa^2)}.
\label{eq:delta1}
\end{equation}
The map $y\mapsto t_S$, on the other hand, rises from zero to a maximum and returns to zero. Two values of $y$ contribute to each $t_S$, and the density has an inverse-square-root singularity at the maximum, 
that is, a caustic. Near the maximum one has $t_S\simeq t_{\max}-c\,(y-y_0)^2$ with $c=[\kappa^2(1+\kappa^2)]^{-1/2}$, which gives $\varphi_S^2\simeq1/[c\,(t_{\max}-t_S)]$. The integral of $\varphi_S^2$ thus 
diverges logarithmically. Quantum mechanics removes the divergence. Let $\eta=t_{\max}-t_S$ denote the distance from the caustic. The two branches $y-y_0\simeq\pm(\eta/c)^{1/2}$ have the densities 
$\varphi_\pm=\frac12(c\,\eta)^{-1/2}\pm b$, where $b$ remains bounded as $\eta\to0$, so that they are equal to leading order. Adding the amplitudes $\sqrt{\varphi_\pm}$ with a relative phase $\chi$ and averaging 
over $\chi$, we find
\begin{equation}
\big\langle|A|^4\big\rangle_\chi=\varphi_+^2+\varphi_-^2+4\varphi_+\varphi_-=\frac{3}{2}\varphi_S^2-2b^2,
\label{eq:interf}
\end{equation}
where $\varphi_S=\varphi_++\varphi_-$. The difference between the branches thus enters only through the bounded term $2b^2$, which contributes to $O(1)$. The average is justified where $\chi$ varies rapidly.
Since $\chi\sim d\eta^{3/2}$ near the caustic, this requires $\eta\gg d^{-2/3}$, which corresponds to the Airy scale~\cite{BerryMount1972} $\delta k\sim d^{1/3}$. Within the Airy region, $\eta\lesssim d^{-2/3}$,
the squared density saturates at a value of order $d^{2/3}$. As the width of the region is of order $d^{-2/3}$, its contribution is also $O(1)$ and leaves the coefficient of the logarithm unchanged. The Airy function
matches the outer region with the same factor, because the mean of $\mathrm{Ai}^4(-z)$ tends to $3/(8\pi^2z)$ for large $z$, which is $\tfrac32$ times the square of the mean of $\mathrm{Ai}^2(-z)$. The logarithm
therefore comes from the range $d^{-2/3}\ll\eta\ll1$, over which $\int\dd\eta/\eta\simeq 2\ln d/3$. With $\varphi_S^2\simeq1/(c\,\eta)$, the two factors combine to $(3/2)\cdot (2/3)\cdot c^{-1}\ln d$,
and we obtain
\begin{equation}
d^2\,\delta_S=\kappa\sqrt{1+\kappa^2}\ln d+O(1).
\label{eq:log}
\end{equation}
Exact sums confirm both statements. For $d=1281$ and $\kappa=1/4$, $1/2$, and $1$ we find $d^2\delta=5.0196$, $1.0667$, and $0.1667$, which coincide with Eq.~\eqref{eq:delta1} to all digits shown. The slopes of 
$d^2\delta_S$ with respect to $\ln d$, taken between $d=161$ and $1281$, are $0.2575$, $0.5601$, and $1.4141$, whereas Eq.~\eqref{eq:log} predicts $0.2577$, $0.5590$, and $1.4142$. Figure~\ref{fig:cost}(b) displays 
the comparison.

Eqs.~\eqref{eq:delta1} and~\eqref{eq:log} suggest an asymptotic scaling for the optimal spectral parameter. Although these estimates were obtained at fixed $\kappa>0$, we assume that their leading terms remain 
valid in the slowly varying regime $\kappa=\mathcal O((\ln d)^{-1/3})$. Under this assumption, minimizing $1/(3\kappa^2)+\kappa\ln d$ yields
\begin{equation}
\frac{u^*}{d}\simeq\Big(\frac{2}{3\ln d}\Big)^{1/3},\qquad
1-r(u^*)\simeq\frac{1}{d^2}\Big(\frac{3\ln d}{2}\Big)^{2/3}.
\label{eq:opt}
\end{equation}
At the best spectral parameter the scaled deficit $(1-r)d^2$ thus grows only as $(\ln d)^{2/3}$, more slowly than the $\ln d$ found at fixed $\kappa$, because $u^*/d$ itself decreases with $d$. The corrections 
to these leading terms decrease slowly. At $d=641$, Eq.~\eqref{eq:opt} gives $u^*/d=0.47$ and $(1-r)d^2=4.5$, compared with the exact values $0.42$ and $4.77$.

\begin{table}
\caption{\label{tab:spin}Largest normalized entangling power for two spins $s$. The columns list the maximum $r_R$ over the $R$ matrices~\eqref{eq:rho}, its position $u^*$, the largest value $r_{\rm sym}$ found 
numerically among all $\SU(2)$-symmetric gates, and the bound of Theorem~\ref{th:bound}.}
\begin{ruledtabular}
\begin{tabular}{ccd{1.4}d{2.3}d{1.4}d{1.4}}
$s$ & $d$ & \multicolumn{1}{c}{$r_R$} & \multicolumn{1}{c}{$u^*$} & \multicolumn{1}{c}{$r_{\rm sym}$} & \multicolumn{1}{c}{Bound}\\
\colrule\rule{0pt}{2.6ex}%
$1/2$ & 2 & 0.5000 & 1.000 & 0.5000 & 0.5000\\
1 & 3 & 0.7960 & 1.754 & 0.8086 & 0.8125\\
$3/2$ & 4 & 0.8629 & 2.490 & 0.8966 & 0.9000\\
2 & 5 & 0.9120 & 2.681 & 0.9302 & 0.9375\\
$5/2$ & 6 & 0.9348 & 3.587 & 0.9534 & 0.9571\\
3 & 7 & 0.9503 & 3.592 & 0.9656 & 0.9688\\
5 & 11 & 0.9775 & 5.416 & 0.9859 & 0.9875\\
10 & 21 & 0.9931 & 10.710 & 0.9963 & 0.9966\\
40 & 81 & 0.9994 & 36.964 & \multicolumn{1}{c}{---} & 0.9998\\
\end{tabular}
\end{ruledtabular}
\end{table}

\subsection{Entangling-power cost of the rational Yang-Baxter family}

Within the rational Yang-Baxter family considered in Eq.~\eqref{eq:rho}, the $2s$ independent relative phases of a general symmetric gate are restricted to a one-parameter curve. To see what this restriction costs, 
we maximized $r$ over all phases $\rho_J$ numerically, starting from 300 random points for each $d$. The values in Table~\ref{tab:spin} are therefore lower estimates of the true maxima. The two maxima coincide for 
$s=1/2$, where the gates are the same. For $s=1$ the $R$ matrix reaches $0.7960$ and the best symmetric gate $0.8086$, and for $s=5$ the values are $0.9775$ and $0.9859$. The other known solutions entangle less. 
For $1\le s\le3$ the largest value that we found among those not equivalent to Eq.~\eqref{eq:rho} is $0.658$, reached by the exceptional solution at $s=3$, where the family~\eqref{eq:rho} attains $0.9503$.

The comparison is clearer in terms of the scaled deficit $(1-r)d^2$, shown in Fig.~\ref{fig:cost}(a). For the best symmetric gates with $3\le d\le21$ this quantity lies between $1.64$ and $1.76$, only slightly above 
the limit $14/9\simeq1.56$ of Eq.~\eqref{eq:149}. For the $R$ matrix it grows from $1.84$ at $d=3$ to $4.77$ at $d=641$, consistent with Eq.~\eqref{eq:opt}. Integrability thus costs little in absolute terms, since both 
deficits vanish as $d\to\infty$. Relative to the best symmetric gate, however, the deficit of the $R$ matrix increases as $(\ln d)^{2/3}$ if the optimal scaled deficit stays bounded, as the numerical data suggest. 
The semiclassical picture traces this increase to the caustic in $t_S$, which is present for every $\kappa$ and which a single parameter cannot remove.

\section{Vector representations of \texorpdfstring{$\Or(N)$}{O(N)} and \texorpdfstring{$\Sp(N)$}{Sp(N)}}\label{sec:vector}

For the vector representation, $d=N$, of the orthogonal or the symplectic group (with $N$ even in the latter case), $V\otimes V$ has three components: the symmetric subspace, the antisymmetric subspace, and a singlet 
that is split off from the former for $\Or(N)$ and from the latter for $\Sp(N)$. We denote the corresponding phases by $\rho_+$, $\rho_-$, and $\rho_0$, and define
\begin{equation}
a=\frac{\rho_++\rho_-}{2},\quad b=\frac{\rho_+-\rho_-}{2},\quad c=\frac{\rho_0-\rho_\pm}{N},
\label{eq:abc}
\end{equation}
where the upper sign refers to $\Or(N)$ and the lower one to $\Sp(N)$. Then $U=a\id+bS+cK$, where $K$ is $N$ times the projector onto the singlet. The space $V\otimes V^*$ consists of the trivial representation, 
the adjoint representation, whose dimension is $D_{\rm ad}=N(N\mp1)/2$, and a third one of dimension $N^2-1-D_{\rm ad}$. The probabilities are
\begin{equation}
p_0=\Big|a+\frac{b+c}N\Big|^2,\quad p_1=\Big|\frac{b+c}N\Big|^2,\quad p_{\rm ad}=\Big|\frac{b-c}N\Big|^2.
\label{eq:pvec}
\end{equation}
For $US$ one replaces $(\rho_+,\rho_-,\rho_0)$ by $(\rho_+,-\rho_-,\pm\rho_0)$.

\begin{theorem}\label{th:vector}
Let $U$ be a unitary that commutes with the vector representation of $\Or(N)$ or $\Sp(N)$, and let $\cos\alpha=|a|$ and $\sin\alpha=|b|$. Then
\begin{equation}
r(U)=\frac{1}{2}\sin^2 2\alpha+O(1/N^2),
\label{eq:vec}
\end{equation}
where the correction is uniform in $\rho_+$, $\rho_-$, and $\rho_0$.
\end{theorem}

\begin{proof}
Since the phases have unit modulus, $|a|^2+|b|^2=1$ and $\Ree(a^*b)=(|\rho_+|^2-|\rho_-|^2)/4=0$. Moreover, $|c|\le2/N$. The term of order $1/N$ in $p_0$ is $2\Ree(a^*b)/N$ and therefore vanishes, which leaves 
$p_0=|a|^2+O(1/N^2)$. The other two probabilities are at most $(1+2/N)^2/N^2$ and there are fewer than $N^2$ of them, so that they add $O(1/N^2)$ to $\sum_kD_kp_k^2$. Hence $\delta=\cos^4\alpha+O(1/N^2)$. The 
passage to $US$ exchanges $|a|$ and $|b|$, which gives $\delta_S=\sin^4\alpha+O(1/N^2)$. The claim follows from Eq.~\eqref{eq:r} and $1-\cos^4\alpha-\sin^4\alpha=(\sin^2 2\alpha)/2$.
\end{proof}

To leading order, the singlet plays no role and the gate behaves as the $\SU(N)$ gate~\eqref{eq:frac}. The largest value of $r$ thus tends to $1/2$ for both families, whether or not the gate solves the YBE. 
In all the cases we sampled ($N\le200$, 4000 random gates for each group), the difference between $r$ and $(\sin^2 2\alpha)/2$ was smaller than $8/N^2$. Theorem~\ref{th:bound}, applied to $\SO(N)$ or $\Sp(N)$, 
is much weaker here. As $n=N(N\mp1)/2$, it only gives $r\le3/4$ in the limit. Although $\Or(N)$ is disconnected, every $\Or(N)$-symmetric gate is also symmetric under the identity component $\SO(N)$, to which 
Theorem~\ref{th:bound} applies.

\begin{figure*}
\includegraphics[width=0.97\textwidth]{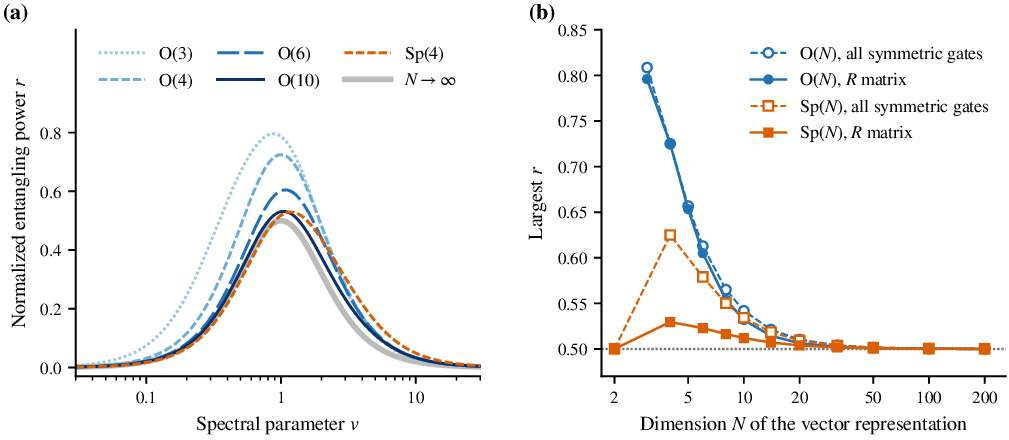}
\caption{\label{fig:vector}In the vector representations the entangling power approaches the $\SU(N)$ value $1/2$ as $N$ grows. (a) Normalized entangling power of the $R$ matrices~\eqref{eq:Rvec}; the thick line is 
the limit $2v^2/(1+v^2)^2$. (b) Largest $r$ for the $R$ matrices (filled symbols) and for all symmetric gates (open symbols, numerical optimization). The dotted line marks $1/2$.}
\end{figure*}

The rational $R$ matrix of $\Or(N)$ was found by Zamolodchikov and Zamolodchikov~\cite{Zamolodchikov1979}, and both families are given, for example, in Refs.~\cite{Jimbo1989,Isaev2025}. In the braid form~\eqref{eq:ybe}, 
and with $\rho_+=1$, the phases are
\begin{equation}
\rho_-=\frac{1+\ii v}{1-\ii v},\quad
\rho_0=\begin{cases}\rho_-\,\dfrac{N/2-1+\ii v}{N/2-1-\ii v}&\Or(N),\\[2.2ex]
\dfrac{N/2+1+\ii v}{N/2+1-\ii v}&\Sp(N).\end{cases}
\label{eq:Rvec}
\end{equation}
Here $\tan\alpha=|v|$, so that Theorem~\ref{th:vector} gives $r\to2v^2/(1+v^2)^2$ at fixed $v$, in agreement with Fig.~\ref{fig:vector}(a). For $\Or(3)$ this is the spin-1 gate of Sec.~\ref{sec:spin} with $u=2v$.

Table~\ref{tab:vector} and Fig.~\ref{fig:vector}(b) list the largest values for finite $N$. In both families the $R$ matrix entangles more than any $\SU(N)$ gate if $N\ge3$. The orthogonal family decreases with 
$N$ from $0.7960$ at $N=3$, whereas the symplectic one starts from $1/2$ at $N=2$, where $\Sp(2)=\SU(2)$, passes through $0.5296$ at $N=4$, and decreases afterwards. The case $\Or(4)$ is special because the $R$ 
matrix reaches the largest value possible for any symmetric gate, $r=29/40$. The reason is the local isomorphism $\SO(4)\simeq\SU(2)\times\SU(2)$: at $v=1$ the phases are $1$, $\ii$, $-1$, and the gate is the 
tensor product of two $\sqrt{\rm SWAP}$ gates. Each of them has $\sum_i\lambda_i^2=7/16$, both for the gate itself and after multiplication with the swap, which leads to $\delta=\delta_S=(7/16)^2-1/16$ and hence 
to $r=29/40$. That no symmetric gate exceeds this value can be proved directly.

\begin{proposition}\label{pr:O4}
Every unitary that commutes with the vector representation of $\Or(4)$ obeys $r(U)\le29/40$. Equality holds if and only if $\rho_0=-\rho_+$ and $\rho_-=\pm\ii\rho_+$.
\end{proposition}

\begin{proof}
Choose the global phase such that $\rho_\pm$ and $\rho_0$ take the form $\rho_+=e^{\ii\theta}$, $\rho_0=e^{-\ii\theta}$, and $\rho_-=e^{\ii\phi}$, and set $w=\cos^2\theta$. For $N=4$, Eq.~\eqref{eq:pvec} gives 
$p_k=M_k-L_k$ for the components of dimension $D_k=1,6,9$, where
\begin{equation}
M_k=\frac{25+9w}{64},  \frac{5-3w}{64}, \frac{1+w}{64},
\end{equation}
and $L_{\rm ad}=(2\cos\theta\cos\phi+4\sin\theta\sin\phi)/64$, $L_1=2\cos\theta\cos\phi/64$, $L_0=-6L_{\rm ad}-9L_1$. Multiplication by $S$ replaces $\phi$ by $\phi+\pi$ and thus reverses the sign of every $L_k$. 
Therefore
\begin{align}
\delta+\delta_S&=2\sum_kD_k(M_k^2+L_k^2)-\frac{1}{8}\nonumber\\
&=\frac{49+18w+9w^2}{128}-\frac{1}{8}+2\sum_kD_kL_k^2\nonumber\\
& \ge\frac{33}{128},
\end{align}
and Eq.~\eqref{eq:r} yields $r\le29/40$. Equality requires $w=0$ and $L_k=0$, i.e., $\cos\theta=\sin\phi=0$, which is the stated condition.
\end{proof}

\begin{table}
\caption{\label{tab:vector}Largest normalized entangling power for the vector representations. The columns have the same meaning as in Table~\ref{tab:spin}, and $v^*$ is the optimal spectral parameter in 
Eq.~\eqref{eq:Rvec}.}
\begin{ruledtabular}
\begin{tabular}{ld{1.4}d{1.3}d{1.4}d{1.4}}
Group & \multicolumn{1}{c}{$r_R$} & \multicolumn{1}{c}{$v^*$} & \multicolumn{1}{c}{$r_{\rm sym}$} & \multicolumn{1}{c}{Bound}\\
\colrule\rule{0pt}{2.6ex}%
$\Or(3)$ & 0.7960 & 0.877 & 0.8086 & 0.8125\\
$\Or(4)$ & 0.7250 & 1.000 & 0.7250 & 0.8000\\
$\Or(5)$ & 0.6533 & 1.062 & 0.6568 & 0.7917\\
$\Or(6)$ & 0.6050 & 1.078 & 0.6129 & 0.7857\\
$\Or(10)$ & 0.5318 & 1.044 & 0.5419 & 0.7727\\
$\Or(50)$ & 0.5009 & 1.002 & 0.5016 & 0.7549\\
\colrule\rule{0pt}{2.6ex}%
$\Sp(4)$ & 0.5296 & 1.179 & 0.6250 & 0.6667\\
$\Sp(6)$ & 0.5229 & 1.084 & 0.5790 & 0.7000\\
$\Sp(10)$ & 0.5120 & 1.033 & 0.5341 & 0.7222\\
$\Sp(50)$ & 0.5007 & 1.001 & 0.5016 & 0.7449\\
\end{tabular}
\end{ruledtabular}
\end{table}

\section{Discussion}\label{sec:discussion}

The results show that the local dimension alone does not decide how strongly a symmetric gate can entangle. In the vector representations of the classical groups, $n$ grows as $d^2$ and the largest entangling 
power remains near one half of the absolute maximum. For spin $s$, by contrast, $n=3$ is fixed while $d$ grows, and both the general symmetric gate and the YBG approach the maximum. What matters in Theorem~\ref{th:bound} 
is the ratio $n/(d^2-1)$, that is, the fraction of local operators that are conserved charges. From a practical point of view, a high-spin representation is therefore the better choice if a symmetric gate with 
nearly maximal entangling power is needed. In the range of dimensions investigated numerically, $u\approx d/2$ is a useful estimate of the optimal spectral parameter. Its exact value matters little because the 
maximum is broad: for $s=20$, $r$ already exceeds $0.97$ at $u=4$.

The bound of Theorem~\ref{th:bound} is attained in the fundamental representation of $\SU(N)$, nearly attained for $\SU(2)$, and far from attained for the vector representations of $\Or(N)$. Its derivation uses 
only the conserved charges. In the orthogonal case other local operators, which are not charges, are also restricted by the small number of invariant channels, and a sharper bound would have to include them.

The results have several limitations. Equations~\eqref{eq:delta1}--\eqref{eq:opt} rest on a semiclassical argument and on numerical evidence, so that a rigorous proof, for instance by uniform asymptotics of 
Racah polynomials, is still needed. The same holds for the rate of convergence in Theorem~\ref{th:limit}, for which the numerical data suggest $1/d^2$. Except for $\Or(4)$, where Proposition~\ref{pr:O4} applies, 
the maxima over all symmetric gates come from local optimization and are not certified. Finally, except in the comparison with the other known $\SU(2)$-symmetric solutions, we have considered only rational $R$ 
matrices of the classical groups in their simplest representations. The exceptional groups, for which explicit solutions are available~\cite{Isaev2025}, and higher representations of $\SU(N)$, where $V\otimes V$ 
can contain a component more than once, are natural next cases. Theorem~\ref{th:bound} applies to them without change.

A second direction concerns circuits. The gates studied here generate integrable brickwork circuits, and the operator entanglement in circuits with constant YBGs is bounded in several cases~\cite{Pozsgay2026}.
Whether the large entangling power of a single high-spin gate leaves a trace in the dynamics of such a circuit, at least at intermediate times, is a question that the present results make accessible.

A further consequence of our results concerns the distinction between maximal entangling power and perfect-tensor behavior. Although the normalized entangling power of the spin-$s$ YBGs can approach unity in the 
large-spin limit, angular momentum conservation prevents the two relevant reduced Choi states from simultaneously approaching the maximally mixed state in trace distance. The lower bound in Eq.~\eqref{eq:tracenorm} 
survives the limit $d\to\infty$, revealing a residual constraint imposed by the symmetry that becomes invisible to the normalized entangling power. This highlights the importance of the choice of distance measure 
when assessing approximate perfect tensors in high-dimensional quantum systems.

\begin{acknowledgments}
The author received no specific funding for this work.
\end{acknowledgments}

\section*{Data availability}

The data that support the findings of this article, together with the program that generates them, are available in the Supplemental Material~\cite{SM}.

\appendix

\section{Comparison with covariant codes}\label{app:codes}

Let $V$ be irreducible and let $U$ be symmetric. We encode $V$ into three systems by applying $U$ to $V\otimes V$, where the second factor is one half of a maximally entangled pair on $V\otimes V^*$. 
This is a covariant code with outputs $A'$, $B'$, and $\tilde B$. The erasure of $\tilde B$ is harmless, because $\tilde B$ is uncorrelated with the encoded system. Consider the erasure of $A'$. The 
environment then holds $A'$, and by the theorem of B\'eny and Oreshkov~\cite{Beny2010} the smallest recovery error $\epsilon$, measured by the entanglement fidelity through $\epsilon=\sqrt{1-F^2}$, is 
governed by the fidelity between the joint state of reference and environment and a product state. Covariance allows us to take the recovery covariant. For such a recovery, the convexity of the entanglement 
fidelity in the input state, together with twirling over $G$, shows that the maximally mixed input is the worst one. We thus have
\begin{equation}
F^2=\frac{(\Tr\sqrt\sigma)^2}{d^2}\ge\frac{1}{d^2\Tr\sigma^2}=\frac{1}{1+d^2\delta},
\label{eq:F}
\end{equation}
where $\sigma$ is the state used in the proof of Theorem~\ref{th:bound}, and where H\"older's inequality $(\Tr\sqrt\sigma)^2\Tr\sigma^2\ge(\Tr\sigma)^3$ has been applied. The error $\epsilon'$ for the 
erasure of $B'$ is related to $\delta_S$ in the same way.

Now take a charge $T$ with largest and smallest eigenvalues separated by $\Delta T$, and encode the two corresponding eigenstates. By charge conservation, the changes of $\langle T\rangle$ in $A'$ and 
in $B'$ add up to $\Delta T$. Since a change of $\langle T\rangle$ in one output is at most $\Delta T$ times the trace distance of its two states, the trace distances $D$ and $D'$ in the two outputs 
satisfy $D+D'\ge1$. Lemma~23 of Ref.~\cite{Faist2020} states that $\epsilon\ge D/2$ and $\epsilon'\ge D'/2$, and consequently $\epsilon+\epsilon'\ge1/2$. Equation~\eqref{eq:F} implies 
$d^2\delta\ge\epsilon^2/(1-\epsilon^2)$, which is a convex function of $\epsilon$. The sum $d^2(\delta+\delta_S)$ is therefore smallest at $\epsilon=\epsilon'=1/4$, where it equals $2/15$. This is 
Eq.~\eqref{eq:codebound}.

\section{Non-negative Schmidt probabilities}\label{app:positive}

For spin $s$, normalize the spin components as $H_a=\{3/[s(s+1)d]\}^{1/2}S_a$. On $W_k$ the operator $\sum_aH_a^T\otimes H_a$ is a constant, and the sum of the overlaps in the proof of Theorem~\ref{th:bound} 
becomes
\begin{equation}
\frac{1}{3}\sum_am_a=\sum_k(2k+1)p_k\Big[1-\frac{2k(k+1)}{d^2-1}\Big],
\end{equation}
with the same expression in $q_k$ for $m_a'$. The two add up to $1$ by Eq.~\eqref{eq:conserve}. We minimize $\sum_k(2k+1)(p_k^2+q_k^2)$ under this condition, the normalization of $p$ and $q$, and $p_k,q_k\ge0$. 
Because the problem is convex and symmetric under $p\leftrightarrow q$, we may replace both $p$ and $q$ by their mean, so that $p=q$ and
\begin{equation}
\sum_k(2k+1)k(k+1)\,p_k=\frac{d^2-1}{4}.
\label{eq:moment}
\end{equation}
The minimizer has the form $p_k=B\max[0,\tau-k(k+1)]$, with $B$ and $\tau$ fixed by the normalization and Eq.~\eqref{eq:moment}. If the maximum with zero is never active, one recovers Theorem~\ref{th:bound}. 
This is the case for $s\le2$. The lower limit in Fig.~\ref{fig:cost}(a) is computed from this solution.

For $d\to\infty$ we set $t=k(k+1)/d^2$ and $p_k=\varphi(t)/d^2$. The conditions become $\int\varphi\,\dd t=1$ and $\int t\varphi\,\dd t=1/4$, and they are solved by 
\begin{equation*}
\varphi=\frac{32}{9}\max(0,\frac{3}{4}-t).
\end{equation*}
Hence $\int\varphi^2\dd t=16/9$, and $d^2(\delta+\delta_S)\to2(16/9-1)=14/9$, which is Eq.~\eqref{eq:149}.

\section{Proof of Theorem~\ref{th:limit}}\label{app:limit}

Let $y_J=J(J+1)/d^2$ for $J=0,\dots,d-1$, and let $\mu_d$ be the probability measure that assigns the weight $(2J+1)/d^2$ to $y_J$.

\emph{Step 1: orthogonal polynomials.} Let $T_{kq}$ be the spherical tensors of rank $k$ on $V$, normalized to $\Tr(T_{kq}^\dagger T_{k'q'})=\delta_{kk'}\delta_{qq'}$, and let $O_k=\sum_qT_{kq}\otimes T_{kq}^\dagger$. 
These operators are invariant and satisfy $\Tr(O_kO_l)=(2k+1)\delta_{kl}$. The gate can be expanded as $U=\sum_kc_kO_k$ with $c_k=\Tr(O_kU)/(2k+1)$. The product $(\bm S_1\cdot\bm S_2)\,O_k$ is again invariant and 
contains only ranks that differ from $k$ by at most one, so that it is a combination of $O_{k-1}$, $O_k$, and $O_{k+1}$. For $k<2s$ the coefficient of $O_{k+1}$ cannot vanish. Otherwise, the span of $O_0,\dots,O_k$ 
would be invariant under multiplication by $\bm S_1\cdot\bm S_2$ and would contain all of its powers, which generate a space of dimension $2s+1>k+1$. By induction, $O_k$ is a polynomial of exact degree $k$ in 
$\bm S_1\!\cdot\!\bm S_2$ and thus in $J(J+1)$. If $Q_k(y_J)$ denotes $d/(2k+1)$ times the value of $O_k$ on $V_J$, the orthogonality relation reads
\begin{equation}
\int Q_kQ_l\,\dd\mu_d=\frac{\delta_{kl}}{2k+1},
\end{equation}
and
\begin{equation}
p_k=\frac{|c_k|^2}{d^2}=\Big|\int Q_k\rho\dd\mu_d\Big|^2,\quad \sum_{k=0}^{2s}(2k+1)p_k=1.
\label{eq:pkint}
\end{equation}

\emph{Step 2: Legendre limit.} The first $J+1$ points carry the total weight $(J+1)^2/d^2$. Hence $\mu_d$ converges weakly to the uniform measure on $[0,1]$, together with all its moments. At fixed degree, the 
coefficients of the orthonormal polynomials are continuous functions of the moments because the Gram determinants of the limit are positive. For fixed $k$, therefore, $Q_k(y)$ converges to $P_k(1-2y)$ uniformly 
on $[0,1]$, up to a sign that is irrelevant for $p_k$.

\emph{Step 3: phases.} In terms of gamma functions,
\begin{align}
\rho_J&=\frac{\Gamma(1+\ii u)}{\Gamma(1-\ii u)}\frac{\Gamma(J+1-\ii u)}{\Gamma(J+1+\ii u)}\nonumber\\
&=\frac{\Gamma(1+\ii u)}{\Gamma(1-\ii u)}d^{-2\ii u}y_J^{-\ii u}[1+O(1/J)],\quad J\ge1.
\end{align}
The prefactors have unit modulus and do not depend on $J$, and the integral of the error term with respect to $\mu_d$ is $O(1/d)$. As the function $y^{-\ii u}$ is bounded and discontinuous only at $y=0$, which 
has zero weight in the limit, we obtain
\begin{equation}
p_k\to\Big|\int_0^1y^{-\ii u}P_k(1-2y)\,\dd y\Big|^2=\Big|\frac{(\ii u)_k}{(1-\ii u)_{k+1}}\Big|^2=w_k,
\end{equation}
where $(z)_k=z(z+1)\cdots(z+k-1)$.

\emph{Step 4: no loss of weight.} The limiting weights telescope,
\begin{equation}
(2k+1)w_k=\frac{u^2}{k^2+u^2}-\frac{u^2}{(k+1)^2+u^2},
\label{eq:telescope}
\end{equation}
so that $\sum_k(2k+1)w_k=1$. The sequences $(2k+1)p_k$ and $(2k+1)w_k$ are thus probability distributions, the first of which converges pointwise to the second. By Scheff\'e's lemma, $\sum_k(2k+1)|p_k-w_k|\to0$.
Since $|p_k^2-w_k^2|\le2|p_k-w_k|$, it follows that $\sum_k(2k+1)p_k^2\to\sum_k(2k+1)w_k^2$.

\emph{Step 5: the contribution of $US$.} For $US$ the phase $\rho_J$ is replaced, up to a common sign, by $(-1)^J\rho_J$. At fixed $k$, consider the sequence $g_J=(2J+1)Q_k(y_J)\rho_J$. Successive differences of
$\rho_J$ are $O(1/J)$ and those of $Q_k(y_J)$ are $O(J/d^2)$, which implies that both the largest modulus and the total variation of $g_J$ are $O(d)$. Summation by parts then bounds the alternating sum
$\sum_J(-1)^Jg_J$ by $O(d)$, and hence $q_k=O(1/d^2)$. Because $(2k+1)q_k\le1$, we have for every $K$
\begin{equation}
\sum_k(2k+1)q_k^2\le\sum_{k<K}(2k+1)q_k^2+\frac{1}{2K+1}.
\end{equation}
Letting first $d\to\infty$ and then $K\to\infty$ shows that the sum tends to zero. Together with Eqs.~\eqref{eq:r} and~\eqref{eq:Ek}, this proves Eq.~\eqref{eq:rinf}.

\emph{Closed form.} The function $(2k+1)w_k^2$ has double poles at $k=\pm\ii u$ and $k=-1\pm\ii u$. In its partial-fraction expansion the simple poles add up to a telescoping sum, and the double poles give
$\sum_{k\ge1}(k+\ii u)^{-2}=\psi_1(1+\ii u)$ and its complex conjugate. Collecting the terms yields Eq.~\eqref{eq:closed}. We have compared Eq.~\eqref{eq:closed} with the series~\eqref{eq:rinf} at seven values
of $u$ between $0.1$ and $20$, and the two agree within $2\times10^{-16}$.

\section{Numerical checks}\label{app:numerics}

The program in the Supplemental Material~\cite{SM} evaluates $r$ in two independent ways: from the singular values of the reshuffled $d^2\times d^2$ matrix of $U$, and from Proposition~\ref{pr:formula}. For $d\le6$
the two agree to within $10^{-15}$. The orthogonal polynomials of Appendix~\ref{app:limit} reproduce the exact $6j$ values in Eq.~\eqref{eq:6j} for $s=1$, $5/2$, and $5$ with the same accuracy. The YBE~\eqref{eq:ybe} 
was tested directly for spin $s\le2$, for $\Or(N)$ with $3\le N\le6$, and for $\Sp(2)$, $\Sp(4)$, and $\Sp(6)$, and no matrix element of the difference between the two sides exceeded $2\times10^{-15}$. The other 
$\SU(2)$-symmetric solutions mentioned in Sec.~\ref{sec:spin} were tested in the same way for $1\le s\le3$, with deviations below $10^{-14}$. As a test of Eq.~\eqref{eq:ep}, we also averaged the linear entropy
over $4\times10^5$ random product states for the spin-1 gate at $u=1.754$. The average, $0.39795\pm0.00020$, is consistent with the exact value $0.39800$.

\bibliography{refs}

@article{Yang1967,author={C. N. Yang},title={Some exact results for the many-body problem in one dimension with repulsive delta-function interaction},journal={Phys. Rev. Lett.},volume={19},pages={1312},year={1967},doi={10.1103/PhysRevLett.19.1312}}

@article{Baxter1972,author={R. J. Baxter},title={Partition function of the eight-vertex lattice model},journal={Ann. Phys.},volume={70},pages={193},year={1972},doi={10.1016/0003-4916(72)90335-1}}

@article{Jimbo1989,author={M. Jimbo},title={Introduction to the {Yang--Baxter} equation},journal={Int. J. Mod. Phys. A},volume={4},pages={3759},year={1989},doi={10.1142/S0217751X89001503}}

@article{Isaev2025,author={A. P. Isaev},title={Quantum groups and {Yang--Baxter} equations},journal={Nat. Sci. Rev.},volume={2},pages={100204},year={2025},doi={10.54546/naturalscirev.100204}}

@article{KauffmanLomonaco2004,author={L. H. Kauffman and S. J. Lomonaco},title={Braiding operators are universal quantum gates},journal={New J. Phys.},volume={6},pages={134},year={2004},doi={10.1088/1367-2630/6/1/134}}

@article{Dye2003,author={H. A. Dye},title={Unitary solutions to the {Yang--Baxter} equation in dimension four},journal={Quantum Inf. Process.},volume={2},pages={117},year={2003},doi={10.1023/A:1025843426102}}

@article{Alagic2016,author={G. Alagic and M. Jarret and S. P. Jordan},title={{Yang--Baxter} operators need quantum entanglement to distinguish knots},journal={J. Phys. A: Math. Theor.},volume={49},pages={075203},year={2016},doi={10.1088/1751-8113/49/7/075203}}

@article{Chen2009,author={J.-L. Chen and K. Xue and M.-L. Ge},title={All pure two-qudit entangled states generated via a universal {Yang--Baxter} matrix assisted by local unitary transformations},journal={Chin. Phys. Lett.},volume={26},pages={080306},year={2009},doi={10.1088/0256-307X/26/8/080306}}

@article{Padmanabhan2021,author={P. Padmanabhan and F. Sugino and D. Trancanelli},title={Local invariants of braiding quantum gates associated link polynomials and entangling power},journal={J. Phys. A: Math. Theor.},volume={54},pages={135301},year={2021},doi={10.1088/1751-8121/abdfe9}}

@article{Zhang2024,author={K. Zhang and K. Hao and K. Yu and V. Korepin and W.-L. Yang},title={Geometric representations of braid and {Yang--Baxter} gates},journal={J. Phys. A: Math. Theor.},volume={57},pages={445303},year={2024},doi={10.1088/1751-8121/ad85b2}}

@article{Pourkia2025,author={A. Pourkia},title={Unitary and entangling solutions to the parametric {Yang--Baxter} equation in all dimensions},journal={Phys. Open},volume={23},pages={100263},year={2025},doi={10.1016/j.physo.2025.100263}}

@misc{Pozsgay2026,author={B. Pozsgay},title={On the growth of operator entanglement in brickwork circuits with {Yang--Baxter} gates},year={2026},eprint={2609.05121},archivePrefix={arXiv},primaryClass={cond-mat.stat-mech}}

@article{Duran2020a,author={D. Duran},title={Dynamics of quantum {Fisher} information in the two-qubit systems constructed from the {Yang--Baxter} matrices},journal={Quantum Inf. Process.},volume={19},pages={332},year={2020},doi={10.1007/s11128-020-02847-7}}

@article{Duran2020b,author={D. Duran},title={Enhancement of the quantum parameter estimation in {Yang--Baxter} systems},journal={Int. J. Theor. Phys.},volume={59},pages={2091},year={2020},doi={10.1007/s10773-020-04481-6}}

@article{Duran2020c,author={D. Duran},title={Action in {Hamiltonian} models constructed by {Yang--Baxter} equation: Entanglement and measures of correlation},journal={Chin. J. Phys.},volume={68},pages={426},year={2020},doi={10.1016/j.cjph.2020.08.024}}

@article{Duran2021,author={D. Duran},title={Measurement of `closeness' and distinguishability of the quantum states in {Yang--Baxter} systems},journal={Int. J. Theor. Phys.},volume={60},pages={3087},year={2021},doi={10.1007/s10773-021-04888-9}}

@article{Duran2022,author={D. Duran},title={Dynamics of the quantum coherence under the concatenation of {Yang--Baxter} matrix},journal={Quantum Inf. Process.},volume={21},pages={50},year={2022},doi={10.1007/s11128-021-03399-0}}

@article{Turkmen2025,author={A. T{\"u}rkmen and G. {\c{C}}elebi and B. Dernek and D. Duran},title={Quantum thermometry for the {Hamiltonians} constructed by quantum {Yang--Baxter} equation},journal={Quantum Inf. Process.},volume={24},pages={2},year={2025},doi={10.1007/s11128-024-04622-4}}

@article{Duran2025,author={D. Duran and A. T{\"u}rkmen and G. {\c{C}}elebi and B. Dernek},title={Dynamics in the {Yang--Baxter} systems: Thermal quantum coherence and quantum correlations},journal={Eur. Phys. J. Plus},volume={140},pages={926},year={2025},doi={10.1140/epjp/s13360-025-06877-x}}

@article{Zanardi2000,author={P. Zanardi and C. Zalka and L. Faoro},title={Entangling power of quantum evolutions},journal={Phys. Rev. A},volume={62},pages={030301},year={2000},doi={10.1103/PhysRevA.62.030301}}

@article{Zanardi2001,author={P. Zanardi},title={Entanglement of quantum evolutions},journal={Phys. Rev. A},volume={63},pages={040304},year={2001},doi={10.1103/PhysRevA.63.040304}}

@article{Jonnadula2020,author={B. Jonnadula and P. Mandayam and K. {\.Z}yczkowski and A. Lakshminarayan},title={Entanglement measures of bipartite quantum gates and their thermalization under arbitrary interaction strength},journal={Phys. Rev. Research},volume={2},pages={043126},year={2020},doi={10.1103/PhysRevResearch.2.043126}}

@incollection{Brylinski2002,author={J.-L. Brylinski and R. Brylinski},title={Universal quantum gates},booktitle={Mathematics of Quantum Computation},publisher={Chapman and Hall/CRC},address={Boca Raton},year={2002},eprint={quant-ph/0108062},archivePrefix={arXiv}}

@misc{Beane2026,author={S. R. Beane and R. C. Farrell},title={Local universality of non-local quantum resources in rotationally invariant scattering},year={2026},eprint={2610.06791},archivePrefix={arXiv},primaryClass={quant-ph}}

@misc{LowMcGinnis2026,author={I. Low and N. McGinnis},title={Universal entanglement dynamics of unitary operators},year={2026},eprint={2609.09276},archivePrefix={arXiv},primaryClass={quant-ph}}

@misc{LowGoswami2026,author={I. Low and P. Goswami},title={Entangling power: A probe of symmetry and integrability in quantum many-body systems},year={2026},eprint={2605.20661},archivePrefix={arXiv},primaryClass={quant-ph}}

@article{Kirchner2024,author={T. Kirchner and W. Elkamhawy and H.-W. Hammer},title={Entanglement in few-nucleon scattering events},journal={Few-Body Syst.},volume={65},pages={29},year={2024},doi={10.1007/s00601-024-01897-2}}

@article{Lyu2026,author={K.-F. Lyu and R. Muraleedharan and K. Sinha},title={Entanglement, {Yang--Mills}, and the scattering matrix as an {SU}({N})-equivariant kernel},journal={J. High Energy Phys.},volume={06},number={2026},pages={210},year={2026},doi={10.1007/JHEP06(2026)210}}

@article{Li2017,author={Y. Li and M. Han and M. Grassl and B. Zeng},title={Invariant perfect tensors},journal={New J. Phys.},volume={19},pages={063029},year={2017},doi={10.1088/1367-2630/aa7235}}

@article{Li2018,author={Y. Li and M. Han and D. Ruan and B. Zeng},title={Random {SU}(2) invariant tensors},journal={J. Phys. A: Math. Theor.},volume={51},pages={175303},year={2018},doi={10.1088/1751-8121/aab5de}}

@article{Bernards2024,author={F. Bernards and O. G{\"u}hne},title={Multiparticle singlet states cannot be maximally entangled for the bipartitions},journal={J. Math. Phys.},volume={65},pages={012201},year={2024},doi={10.1063/5.0159105}}

@article{Otto2026,author={F. Otto and R. Mansuroglu and N. Schuch and O. G{\"u}hne and H. Sahlmann},title={Hyperinvariant spin network states -- an {AdS/CFT} model from first principles},journal={J. High Energy Phys.},volume={06},number={2026},pages={145},year={2026},doi={10.1007/JHEP06(2026)145}}

@article{EastinKnill2009,author={B. Eastin and E. Knill},title={Restrictions on transversal encoded quantum gate sets},journal={Phys. Rev. Lett.},volume={102},pages={110502},year={2009},doi={10.1103/PhysRevLett.102.110502}}

@article{Faist2020,author={P. Faist and S. Nezami and V. V. Albert and G. Salton and F. Pastawski and P. Hayden and J. Preskill},title={Continuous symmetries and approximate quantum error correction},journal={Phys. Rev. X},volume={10},pages={041018},year={2020},doi={10.1103/PhysRevX.10.041018}}

@article{Hayden2021,author={P. Hayden and S. Nezami and S. Popescu and G. Salton},title={Error correction of quantum reference frame information},journal={PRX Quantum},volume={2},pages={010326},year={2021},doi={10.1103/PRXQuantum.2.010326}}

@article{Zhou2021,author={S. Zhou and Z.-W. Liu and L. Jiang},title={New perspectives on covariant quantum error correction},journal={Quantum},volume={5},pages={521},year={2021},doi={10.22331/q-2021-08-09-521}}

@article{LiuZhou2023,author={Z.-W. Liu and S. Zhou},title={Approximate symmetries and quantum error correction},journal={npj Quantum Inf.},volume={9},pages={119},year={2023},doi={10.1038/s41534-023-00788-4}}

@article{Kubica2021,author={A. Kubica and R. Demkowicz-Dobrza{\'n}ski},title={Using quantum metrological bounds in quantum error correction: A simple proof of the approximate {Eastin--Knill} theorem},journal={Phys. Rev. Lett.},volume={126},pages={150503},year={2021},doi={10.1103/PhysRevLett.126.150503}}

@article{Yang2022,author={Y. Yang and Y. Mo and J. M. Renes and G. Chiribella and M. P. Woods},title={Optimal universal quantum error correction via bounded reference frames},journal={Phys. Rev. Research},volume={4},pages={023107},year={2022},doi={10.1103/PhysRevResearch.4.023107}}

@article{Kong2022,author={L. Kong and Z.-W. Liu},title={Near-optimal covariant quantum error-correcting codes from random unitaries with symmetries},journal={PRX Quantum},volume={3},pages={020314},year={2022},doi={10.1103/PRXQuantum.3.020314}}

@article{Beny2010,author={C. B{\'e}ny and O. Oreshkov},title={General conditions for approximate quantum error correction and near-optimal recovery channels},journal={Phys. Rev. Lett.},volume={104},pages={120501},year={2010},doi={10.1103/PhysRevLett.104.120501}}

@article{KRS1981,author={P. P. Kulish and N. {\relax Yu}. Reshetikhin and E. K. Sklyanin},title={{Yang--Baxter} equation and representation theory: {I}},journal={Lett. Math. Phys.},volume={5},pages={393},year={1981},doi={10.1007/BF02285311}}

@article{Zamolodchikov1979,author={A. B. Zamolodchikov and {\relax Al}. B. Zamolodchikov},title={Factorized {S}-matrices in two dimensions as the exact solutions of certain relativistic quantum field theory models},journal={Ann. Phys.},volume={120},pages={253},year={1979},doi={10.1016/0003-4916(79)90391-9}}

@article{BerryMount1972,author={M. V. Berry and K. E. Mount},title={Semiclassical approximations in wave mechanics},journal={Rep. Prog. Phys.},volume={35},pages={315},year={1972},doi={10.1088/0034-4885/35/1/306}}

@article{Wilson1980,author={J. A. Wilson},title={Some hypergeometric orthogonal polynomials},journal={SIAM J. Math. Anal.},volume={11},pages={690},year={1980},doi={10.1137/0511064}}

@misc{SM,note={See Supplemental Material for the Python program that recomputes every number and every plotted curve in this paper, together with its printed output and the data files.}}

@article{Chouraqui2024,author={F. Chouraqui},title={The {Yang--Baxter} equation, quantum computing and quantum entanglement},journal={Phys. Scr.},volume={99},pages={115215},year={2024},doi={10.1088/1402-4896/ad7e57}}

@article{Kennedy1992,author={T. Kennedy},title={Solutions of the {Yang--Baxter} equation for isotropic quantum spin chains},journal={J. Phys. A},volume={25},pages={2809},year={1992},doi={10.1088/0305-4470/25/10/010}}

@article{Bytsko2006,author={A. G. Bytsko},title={On higher spin {$U_q(sl_2)$}-invariant {$R$}-matrices},journal={St. Petersburg Math. J.},volume={17},pages={393},year={2006},doi={10.1090/s1061-0022-06-00910-1}}

@article{Bytsko2007,author={A. G. Bytsko},title={An ansatz for {$sl_2$}-invariant {$R$}-matrices},journal={J. Math. Sci.},volume={143},pages={2754},year={2007},doi={10.1007/s10958-007-0162-x}}

\end{document}